\documentclass{svproc}

\usepackage{amsmath,amssymb,mathtools}
\usepackage{graphicx}
\usepackage{booktabs,multirow,array}
\usepackage{algorithm,algpseudocode}
\usepackage{url}
\usepackage{xurl}

\newcommand{\method}{\textsc{DefectPFN}}
\newcommand{\basepfn}{\textsc{TabPFN}}

\begin{document}
\title{DefectPFN: Prior-Fitted Contextual Learning for Heterogeneous Software Defect Prediction}
\author{Radowanul Haque\inst{1}\thanks{Correspondence: haque-r1@ulster.ac.uk} \and
Aftab Ali\inst{1} \and
Sally McClean\inst{1} \and
Mamun Abu-Tair\inst{1} \and
Joost Noppen\inst{2} \and
Adam Ziolkowski\inst{2}}

\authorrunning{R. Haque et al.}

\institute{Ulster University, Belfast, United Kingdom
\and
BT Group, Ipswich, United Kingdom}
\maketitle

\begin{abstract}
Software defect prediction often relies on labelled target-project
data, while cross-project approaches must account for differences
in software metrics and defect distributions. This study investigates
prior-fitted learning for cross-project defect prediction when
target defect labels are unavailable. We propose DefectPFN, which
learns from synthetic source--target tasks covering variations
in metric schemas, defect prevalence, distribution shifts and
source relationships. The framework combines semantic metric
encoding, compatibility-based source selection, a learned
fallback representation and cross-attention. During inference,
DefectPFN uses labelled data from a selected external project
and unlabelled target metrics without target-specific parameter
updates. We evaluate the framework on 31 projects from AEEEM,
JIRA and ReLink against Random Forest, XGBoost and TabPFN,
which use labelled target data. DefectPFN achieves higher
balanced accuracy than TabPFN on AEEEM (0.673 versus 0.601)
and JIRA (0.706 versus 0.649), although TabPFN achieves higher
average precision and ROC-AUC on both datasets. On ReLink,
DefectPFN achieves the highest F1 (0.618), average precision
(0.812) and ROC-AUC (0.861) among the evaluated models.
Further experiments examine target-specific fine-tuning
and architectural ablations, with the latter favouring
single-source selection over multi-source aggregation.
The results show that prior-fitted learning can support
cross-project defect prediction without labelled target
data, although performance varies across datasets and
evaluation metrics.

\keywords{Software defect prediction; prior-fitted networks;
cross-project prediction; tabular foundation models;
heterogeneous software metrics}
\end{abstract}

\section{Introduction}
\label{sec:introduction}

Software defect prediction aims to identify modules that are more
likely to contain defects so that testing, inspection and other
quality-assurance activities can focus on parts of a system
requiring attention \cite{dambros2012evaluating}.
Predictive models commonly use software metrics, including
measures of complexity, size and change activity, together with
historical defect labels \cite{dambros2012evaluating}.
However, the relationship between software metrics and defects
can vary across projects
\cite{zimmermann2009crossproject,nam2018heterogeneous}.
Empirical studies have shown that the choice of dataset and
learning algorithm affects defect prediction performance
\cite{dambros2012evaluating,ghotra2015revisiting}.
This creates a problem when applying an existing predictor to
a new software project with limited labelled data
\cite{hosseini2019systematic}. Cross-project defect prediction uses historical information from
other projects, but source and target data can differ in several
ways. These differences include metric definitions, development
practices, defect prevalence and feature--label relationships
\cite{zimmermann2009crossproject,nam2018heterogeneous}.
Previous studies have examined source-data filtering,
training-project selection, distribution adaptation and
heterogeneous metric alignment
\cite{turhan2009relative,herbold2013training,nam2013transfer,Nam2015HeterogeneousPrediction,haque2024}
Comparative studies have also shown that performance depends
on source selection and evaluation design
\cite{herbold2018comparative,hosseini2019systematic}.
These approaches commonly involve fitting or adapting a
prediction model for a particular transfer setting.
An alternative is to learn a prediction procedure that can
be reused across projects and make predictions using
available external evidence. Prior-data fitted networks (PFNs) learn a prediction procedure
from a distribution of generated supervised tasks. They use
labelled contextual examples to predict unseen observations
without fitting separate model parameters for each new task
\cite{muller2022transformers}.
TabPFN applies this approach to general tabular classification
\cite{hollmann2025tabpfn}, while TabICL extends tabular
in-context learning to larger datasets \cite{qu2025tabicl}.
In their standard settings, these models use labelled examples
from the target dataset as context
\cite{hollmann2025tabpfn,qu2025tabicl}.
However, cross-project defect prediction may require a model
to operate when \emph{no target defect labels are available}.
In this setting, predictions must rely on labelled observations
from another project, where differences between source and
target data may affect performance
\cite{zimmermann2009crossproject,herbold2013training}. Recent tabular research has also examined changes in feature
composition and the use of column semantics.
TabFSBench investigates the effects of feature shifts
\cite{cheng2025tabfsbench}, while ConTextTab incorporates
semantic information into tabular in-context learning
\cite{spinaci2025contexttab}.
Software defect datasets present a related problem: metrics
can differ in identity and availability across projects,
and projects with similar metrics may still have different
relationships between those metrics and defects
\cite{nam2018heterogeneous,zimmermann2009crossproject}.
A defect-oriented prior therefore needs to represent software
metrics and account for the relevance of external source-project
data during prediction. We investigate this setting through \method{}, a prior-fitted
framework for metric-based, module-level defect prediction.
The model learns from synthetic source--target tasks covering
variations in metric schemas, defect prevalence, distribution
shift and source-transfer relationships.
A shared ontology represents canonical metric identities
and metric families. During inference, the model selects
a compatible labelled source project based on schema overlap.
It then combines source information with a learned fallback
representation and uses cross-attention to predict
target-module defect probabilities.
The primary single-source configuration uses labelled
source observations and unlabelled target metrics without
receiving target defect labels or performing target-specific
parameter updates. 

We evaluate \method{} on 31 projects from AEEEM
\cite{dambros2012evaluating}, JIRA \cite{yatish2019predicting}
and ReLink \cite{wu2011relink}.
The comparison includes Random Forest \cite{breiman2001random},
XGBoost \cite{chen2016xgboost} and \basepfn{}
\cite{hollmann2025tabpfn}, which use labelled target-project
training data. The conventional classifiers use these labels
for fitting, whereas \basepfn{} uses them as context.
The results show that \method{} achieves higher balanced
accuracy than \basepfn{} on AEEEM and JIRA, although
\basepfn{} achieves higher average precision and ROC-AUC
on both datasets. On ReLink, \method{} achieves the highest
F1, average precision and ROC-AUC among the evaluated models.
Further experiments examine target-specific fine-tuning and
architectural ablations to assess the effects of source
selection, target conditioning and fallback memory.

The contributions of this study are as follows:
\begin{itemize}

\item We investigate prior-fitted, target-label-free defect
prediction using synthetic source--target tasks that cover
heterogeneous metric schemas, defect prevalence,
distribution shifts and transfer relationships.

\item We develop \method{}, combining semantic metric encoding,
compatibility-based source selection, a learned fallback
representation and cross-attention for prediction using
labelled external source data without target-specific
parameter updates.

\item We evaluate the framework across 31 projects against
target-supervised tabular baselines and analyse the effects
of target-specific fine-tuning and inference-time
architectural variants.

\end{itemize}

\section{Background and Related Work}
\label{sec:related_work}

Software defect prediction has been studied through supervised models trained on project metrics, methods that transfer labelled information between projects, and, more recently, learning procedures intended for reuse across tabular tasks. These areas offer complementary perspectives on the role of data representation, project heterogeneity and contextual evidence in prediction.

\subsection{Software Defect Prediction}
\label{subsec:related_defect}

Metric-based defect prediction represents software entities through code size, complexity, dependencies and development history, with defect labels generally obtained from historical bug records. Supervised classifiers use these observations to estimate whether a module contains a defect. D'Ambros et al. compared defect-prediction approaches across metric sets and datasets \cite{dambros2012evaluating}, while Ghotra et al. examined how classifier choice affects relative model performance \cite{ghotra2015revisiting}. Their investigations show why the reported score of a classifier must be interpreted in relation to its data and experimental setting. Defect labels are often imbalanced, and a model that favours the non-defective class can appear effective under ordinary accuracy. Tantithamthavorn et al. studied rebalancing techniques and reported differences in their effects across classifiers and performance measures \cite{tantithamthavorn2020rebalancing}. Consequently, balanced accuracy and defective-class F1 describe fixed-threshold classification, while average precision and ROC-AUC provide complementary information about ranking. The available metrics also influence the learned relationships. Jiarpakdee et al. examined automated feature selection and its effect on model interpretation \cite{jiarpakdee2020feature}, illustrating how different feature subsets can alter the interpretation of defect predictors.

\subsection{Cross-Project and Heterogeneous Defect Prediction}
\label{subsec:related_cross}

Cross-project defect prediction uses labelled observations from one or more source projects to predict defects in a target project. Its main challenge is that software projects can differ in defect prevalence, feature distributions, development practices and the relationships between metrics and defects. Zimmermann et al. reported considerable variation across source-target combinations \cite{zimmermann2009crossproject}, prompting research into the choice and treatment of external training data. One line of research selects relevant sources. Turhan et al. investigated filtering external defect data \cite{turhan2009relative}, and Herbold studied training-data selection using project-level characteristics \cite{herbold2013training}. Another line seeks more transferable representations. Nam et al. used transfer component analysis to address source-target distribution differences \cite{nam2013transfer} and later investigated heterogeneous defect prediction when projects do not share identical metrics \cite{nam2018heterogeneous}. Source selection and feature alignment address related but distinct difficulties: a compatible set of measurements does not necessarily imply similar defect-generating relationships. Herbold et al. compared cross-project methods under a common benchmark \cite{herbold2018comparative}, while Hosseini et al. reviewed methodological choices and empirical evidence across the literature \cite{hosseini2019systematic}. These studies place source relevance, metric correspondence and evaluation protocol among the central considerations in cross-project prediction. They also distinguish selecting useful external evidence from the subsequent fitting or adaptation of a predictor.

\subsection{Prior-Fitted and Tabular In-Context Learning}
\label{subsec:related_pfn}

PFNs learn a prediction procedure over a distribution of supervised tasks and subsequently make predictions for new tasks conditioned on observations provided as context. Müller et al. showed how a transformer can approximate Bayesian prediction from generated tasks \cite{muller2022transformers}. TabPFN applies this idea to tabular classification, using labelled examples in an unseen dataset as context without gradient-based fitting for that dataset \cite{hollmann2025tabpfn}. TabICL investigates the scaling of tabular in-context learning to larger data contexts \cite{qu2025tabicl}. Learning across tasks does not remove the importance of feature representation. Grinsztajn et al. examined the inductive biases underlying the strong performance of tree-based algorithms on many tabular tasks \cite{grinsztajn2022trees}. TabFSBench studies feature shifts across tabular environments \cite{cheng2025tabfsbench}, while ConTextTab incorporates semantic information about input features into contextual learning \cite{spinaci2025contexttab}. Such research extends tabular modelling beyond the assumption that raw column positions or values are sufficient representations of a task. Representing feature semantics and determining the usefulness of labelled contextual evidence are nevertheless different problems. General-purpose tabular in-context models do not specifically model the selection of labelled external software projects when target defect labels are absent. Conversely, source selection and heterogeneous alignment in cross-project defect prediction are usually studied within project-dependent training or transfer procedures. Their intersection with prior-fitted inference raises the question of how a shared predictive model can use software-metric meaning and selected external evidence under changing source-target relationships.

\section{Problem Formulation}
\label{sec:problem_formulation}

We consider cross-project defect prediction where labelled
data are available from external source projects, but
target-project defect labels are unavailable. Let
$D_S=\{(x_j^S,y_j^S)\}_{j=1}^{n_S}$ represent a labelled
source project, where $x_j^S$ contains software metrics
and $y_j^S\in\{0,1\}$ indicates whether a module is
defective. The target project contains unlabelled modules
$X_T=\{x_i^T\}_{i=1}^{n_T}$. Source and target projects
may differ in their metric spaces and data distributions. The objective is to predict the defect probability of
each target module using a selected labelled source
project. DefectPFN learns shared parameters $\theta^*$
through prior fitting on synthetic tasks. During inference,
these parameters remain fixed, and predictions are given by
\begin{equation}
\hat{\mathbf p}_T =
f_{\theta^*}(X_T,D_{S^*},\mathcal O),
\label{eq:prediction_problem}
\end{equation}
where $D_{S^*}$ is the selected source project and
$\mathcal O$ is the shared metric ontology. No target
defect labels are used for prediction.

\section{DefectPFN Framework}
\label{sec:framework}

\begin{figure}[t]
\centering
\IfFileExists{figures/de.pdf}{\includegraphics[width=\linewidth]{figures/de.pdf}}{%
\IfFileExists{figures/de.png}{\includegraphics[width=\linewidth]{figures/de.png}}{%
\includegraphics[width=\linewidth]{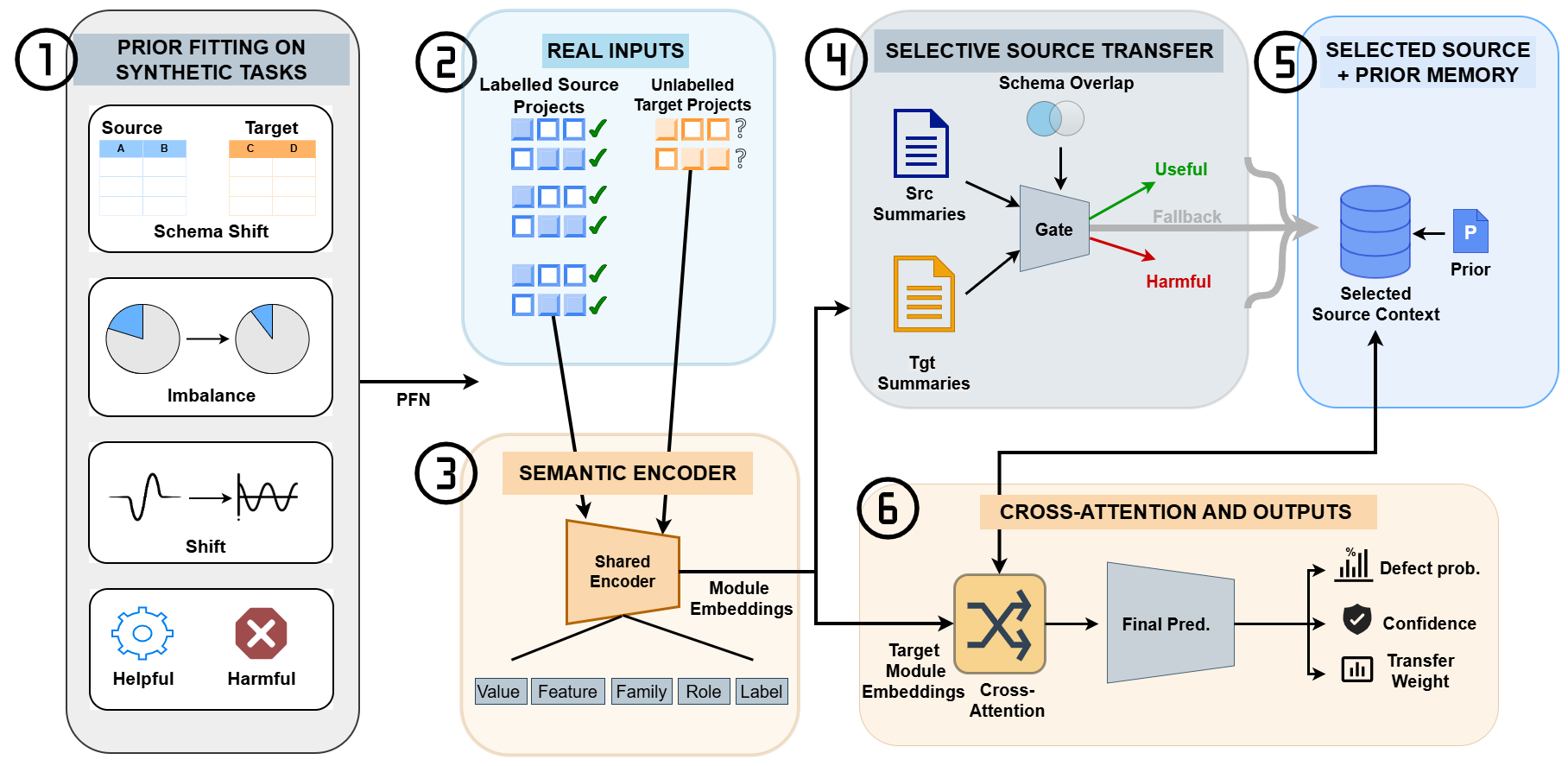}}}
\caption{Overview of the DefectPFN framework, showing
prior fitting and inference.}
\label{fig:framework}
\end{figure}

DefectPFN consists of two phases: prior fitting on synthetic
source--target tasks and inference on real projects using
fixed model parameters. Figure~\ref{fig:framework} shows
the framework, while the following subsections describe
its components and inference procedure.

\subsection{Prior Fitting on Synthetic Tasks}
\label{subsec:prior_fitting}

DefectPFN is trained on 1,000 synthetic source--target tasks
that vary in target size, defect prevalence, metric schemas
and source relationships. The generator balances scenario
categories using episode indices, axis-specific prime-number
schedules and seed 42. This ensures that different settings
are represented during training rather than relying only
on random sampling. Target sizes are sampled log-uniformly within three ranges:
64--400, 400--1,800 and 1,800--7,000 modules. Defect
prevalence is sampled from four categories: moderate
(10--30\%), severe (3--10\%), extreme (0.5--3\%) and
high (30--55\%). The extreme category uses logarithmic
sampling. The number of metrics is based on empirical
feature counts with log-normal variation ($\sigma=0.18$).
Metric families are selected using square-root frequency
weighting, with at least one metric retained from each
selected family. Source--target schema overlap is varied
across full (100\%), high (70--90\%), medium (40--70\%)
and low (15--40\%) settings. Synthetic defect labels are generated using a family-level
structural causal mechanism (SCM). The mechanism combines
feature weights, nonlinear thresholds, interactions and
Gaussian noise. Its intercept is calibrated to the
requested defect prevalence before labels are sampled
from a Bernoulli distribution. Source mechanisms are
constructed by perturbing or reversing the target's
family weights and causal structure. Four source-relation settings control the proportions of
helpful, partially related, irrelevant and harmful sources.
The proportions are 65\%, 28\%, 5\% and 2\% in the
helpful setting; 28\%, 35\%, 18\% and 19\% in the mixed
setting; 10\%, 20\%, 25\% and 45\% in the adversarial
setting; and 0\%, 25\%, 35\% and 40\% in the
no-safe-source setting. The generator records a reference transfer-quality score
for each synthetic source:
\begin{equation}
q_S=\operatorname{clip}\!\left[
\left(0.58 M_S+0.22 D_S+0.20 J_S\right)P_m,\,0,\,1
\right],
\label{eq:synthetic_quality}
\end{equation}
where $M_S=(\cos(\mathbf w_S,\mathbf w_T)+1)/2$
measures the similarity between source and target
mechanism weights. The causal-DAG similarity is
$D_S=\exp(-2.5\Delta_d)$, where $\Delta_d$ is the
mean absolute difference between their DAG descriptors.
$J_S$ denotes the Jaccard similarity between metric-family
sets, and $P_m\in\{1.00,0.92,0.80\}$ represents
measurement shift. The primary checkpoints use a class-weighted
classification objective. Although the implementation
supports auxiliary gate and calibration losses, their
weights are set to zero during prior fitting:
\begin{equation}
\mathcal L_{\mathrm{prior}}=\mathcal L_{\mathrm{cls}}.
\label{eq:prior_loss}
\end{equation}
The transfer gate therefore learns through the
classification objective rather than direct supervision
from $q_S$. Positive-class weighting is calculated from
the labelled query distribution of each synthetic task. The generator uses empirical information about feature
counts, value distributions, missingness and feature--label
correlations from AEEEM, JIRA, ReLink and Tera-PROMISE.
The metric ontology is constructed from the available
dataset columns. These properties inform synthetic task
generation, but the generated observations do not copy
individual real-project records.

\subsection{Semantic Metric Encoding}
\label{subsec:semantic_encoding}

Software projects can differ in metric names, feature counts
and measurement conventions. DefectPFN uses a shared ontology
$\mathcal O$ to map each metric to its canonical identity,
metric family and value type. The feature representation combines the normalised metric
value with learned embeddings for feature identity, family,
source/target role and label state. Separate masks distinguish
observed values, missing measurements and features absent
from the project schema. Masked attention pooling combines
metric representations into fixed-dimensional module
embeddings. A Transformer-based project encoder then
processes the module embeddings and constructs a project
summary \cite{vaswani2017attention}. Source modules include their defect labels, while target
modules use an unknown-label input state. The resulting
representations allow the model to process projects with
different metric schemas.

\subsection{Selective Source Transfer}
\label{subsec:selective_source}

DefectPFN selects source projects using metric compatibility.
Let $F_S$ and $F_T$ denote the canonical metric sets of
source $S$ and target $T$, and let $G_S$ and $G_T$ denote
their metric-family sets. Their overlap is measured as
\begin{equation}
o_{\mathrm{can}}(S,T)=\frac{|F_S\cap F_T|}{|F_T|},
\qquad
o_{\mathrm{fam}}(S,T)=\frac{|G_S\cap G_T|}{|G_T|}.
\label{eq:overlaps}
\end{equation}
For nonempty target sets, the compatibility score is
\begin{equation}
r(S,T)=0.6\,o_{\mathrm{can}}(S,T)
     +0.4\,o_{\mathrm{fam}}(S,T).
\label{eq:compatibility}
\end{equation}

Sources without canonical metric or metric-family overlap
are excluded. The primary configuration selects the
highest-ranked compatible source $S^*$, while the
multi-source configuration retains several candidates.
At least one compatible source is required. Source
selection uses metric information without target
defect labels. Metric compatibility does not necessarily indicate
similar defect relationships between projects.
DefectPFN therefore estimates source and fallback
scores using the encoded project summaries, their
absolute difference, element-wise interaction and
overlap measures. In the single-source configuration,
the scores are normalised as
\begin{equation}
(w_S,w_P)=\operatorname{softmax}(a_S,a_P),
\qquad w_S+w_P=1.
\label{eq:gate}
\end{equation}
The resulting weights determine the contribution of
the selected source and fallback representation.
The single-source configuration uses the same trained
checkpoint as the multi-source model, with additional
source candidates masked during inference.

\subsection{Source Context and Fallback Representation}
\label{subsec:memory}

The selected source provides contextualised module
embeddings $\mathbf H^{S^*}$ and a project summary
$\mathbf p^{S^*}$. DefectPFN also uses a learned prior
token $\boldsymbol\pi$ together with the target-project
summary $\mathbf p^T$ to construct the fallback
representation. The contextual memory is defined as
\begin{equation}
\mathbf M=\left[
  w_S\mathbf H^{S^*};\;
  w_S\mathbf p^{S^*};\;
  w_P(\boldsymbol\pi+\mathbf p^T)
\right],
\label{eq:memory}
\end{equation}
where semicolons indicate concatenation of memory tokens.
The source and fallback weights control their relative
contributions to the memory. The target summary allows
the fallback representation to depend on the target
project's metric information.

\subsection{Cross-Attention and Module Prediction}
\label{subsec:crossattn}

Target-module embeddings are used as queries over the
contextual memory. Multi-head attention allows each
target module to retrieve information from the source
and fallback representations \cite{vaswani2017attention}:
\begin{equation}
\mathbf Z^T=\operatorname{MultiHeadAttention}
(\mathbf H^T,\mathbf M,\mathbf M).
\label{eq:cross_attention}
\end{equation}

The retrieved representation is combined with the
target-module embedding and target-project summary
before being passed to the prediction head. DefectPFN
outputs a defect probability for each module, along
with confidence and transfer-weight estimates.
Only defect probabilities are used to calculate the
reported classification and ranking metrics.

\subsection{Inference Procedure}
\label{subsec:inference}

Algorithm~\ref{alg:inference} summarises the primary
single-source inference procedure. Candidate projects
are ranked by metric compatibility, and at most 128
labelled modules are sampled from the selected source.

\begin{algorithm}[t]
\caption{DefectPFN single-source inference}
\label{alg:inference}
\begin{algorithmic}[1]
\Statex \textbf{Input:} Unlabelled target modules $Q_T$;
labelled candidate sources $\mathcal S$;
ontology $\mathcal O$; fixed parameters $\theta^*$
\Statex \textbf{Output:} Target defect probabilities
$\hat{\mathbf y}_{Q_T}$

\State Map source and target metrics through $\mathcal O$

\ForAll{$S\in\mathcal S$}
    \State Compute canonical-feature and family overlap
    \State Calculate compatibility $r(S,T)$
\EndFor

\State Select the highest-ranked compatible source $S^*$
\State Sample at most 128 labelled source modules
\State Encode source and unlabelled target modules
\State Compute project summaries and source--fallback weights
\State Construct contextual memory $\mathbf M$
\State Apply cross-attention to target-module embeddings
\State Predict defect probabilities without updating $\theta^*$
\State \Return $\hat{\mathbf y}_{Q_T}$

\end{algorithmic}
\end{algorithm}

\section{Experimental Evaluation}
\label{sec:evaluation}

We evaluate the predictive performance of DefectPFN,
the effect of target-specific fine-tuning and the
contribution of different inference components.
The evaluation addresses three research questions:

\begin{itemize}
\item \textbf{RQ1:} How does \method{} compare with
target-supervised classifiers and \basepfn{} without
using target defect labels?

\item \textbf{RQ2:} How does target-specific fine-tuning
affect the performance of \method{}?

\item \textbf{RQ3:} How do source selection, target
conditioning, source weighting and fallback memory
affect prediction?
\end{itemize}

\subsection{Datasets and Preprocessing}
\label{subsec:datasets}

We evaluate DefectPFN using three software defect datasets:
AEEEM \cite{dambros2012evaluating}, JIRA
\cite{yatish2019predicting} and ReLink
\cite{wu2011relink}. These datasets differ in project
count, metric dimensionality and defect prevalence.
Table~\ref{tab:datasets} summarises the processed data,
which contain 42,666 modules from 31 projects, including
7,007 labelled defective modules.

\begin{table}[t]
\centering\small
\caption{Software defect datasets used in the evaluation.}
\label{tab:datasets}
\begin{tabular}{lrrrr}
\toprule
Dataset & Projects & Metrics & Modules & Defect rate \\
\midrule
AEEEM & 5 & 15 & 5,371 & 15.88\% \\
JIRA & 23 & 65 & 36,668 & 16.16\% \\
ReLink & 3 & 26 & 627 & 36.20\% \\
\midrule
Total & 31 & 15--65 & 42,666 & 16.42\% \\
\bottomrule
\end{tabular}
\end{table}

Metric names are mapped to canonical identities using
the shared ontology. When multiple columns correspond
to the same canonical metric, their available numerical
values are averaged. For zero-target-label inference,
negative values are clipped to zero before applying
the $\log(1+x)$ transformation. Each metric is then
normalised using the project's median and interquartile
range, with a standard-deviation fallback when the
interquartile range is near zero. Normalisation uses metric values without defect labels.
Separate masks distinguish missing measurements from
features absent from the project schema. Defect labels
are converted to binary values for source context and
evaluation. Dataset construction and measurement choices
can influence defect prediction performance
\cite{shepperd2013data}.

\subsection{Baseline Models and Supervision Settings}
\label{subsec:baselines}

We compare \method{} with Random Forest
\cite{breiman2001random}, XGBoost
\cite{chen2016xgboost} and \basepfn{}
\cite{hollmann2025tabpfn}. Random Forest and XGBoost
are trained using labelled target-project data.
These classifiers provide reference results for
tabular prediction \cite{grinsztajn2022trees}.
\basepfn{} uses labelled target examples as context
without updating its pretrained parameters. In contrast, the primary \method{} configuration uses
labelled data from a selected external source project
and unlabelled target metrics. It does not use target
defect labels for training or contextual inference.
We also evaluate \method{}-FT, which starts from
the prior-fitted checkpoint and uses labelled target
data for fine-tuning and within-project context.
The comparisons therefore include models with
different access to target labels.

\subsection{Evaluation Protocol and Metrics}
\label{subsec:protocol}

For cross-project inference, the target project is
excluded from the candidate source projects. Sources
are ranked using the metric compatibility score in
Eq.~\eqref{eq:compatibility}, and the highest-ranked
compatible source is selected. Up to 128 labelled
source modules are sampled, with both defect classes
represented when available. Target modules are processed
in batches of at most 512, with their label-input
states set to unknown. Ground-truth target labels
are used only for evaluation. The primary configuration uses one selected source,
while \method{}-Multi retains several compatible
sources. Both configurations use the same pretrained
checkpoint, with source availability controlled
during inference. For target-specific fine-tuning, \method{}-FT uses
five stratified folds within each project. Each fold
starts from the original prior-fitted checkpoint.
Only the training fold is used for parameter updates
and labelled context. Within each adaptation episode,
support and training-query samples are disjoint,
while the held-out fold is used for evaluation.
The fine-tuned and source-only configurations therefore
differ in both target-label availability and evaluation
procedure, and their results are compared descriptively. We report balanced accuracy, defective-class F1,
average precision (AP) and ROC-AUC. Balanced accuracy
measures the average recall across both classes,
while F1 combines precision and recall at a decision
threshold of 0.5. AP is calculated using
\texttt{average\_precision\_score} and measures
precision--recall performance across the ranked
predictions. ROC-AUC evaluates discrimination across
classification thresholds. The same metrics are
used for the architectural ablations.

\subsection{Implementation Details}
\label{subsec:implementation}

All six inference configurations use the same
prior-fitted checkpoint and metric ontology.
Architectural ablations modify inference pathways
or masks without retraining the model. The zero-target-label and ablation evaluations use
seed 42, a maximum source context of 128 modules
and target batches of 512. For target-specific
fine-tuning, we use AdamW with 50 gradient-update
steps, a learning rate of $10^{-5}$ and weight
decay of $10^{-4}$. Adaptation episodes use a
25\% query fraction within the training fold.
The fine-tuning implementation also supports
auxiliary gate and calibration losses, whereas
the primary prior-fitted checkpoints use only
the classification objective.

\section{Results and Discussion}
\label{sec:results}

This section presents the comparison with baseline models,
the effect of target-specific fine-tuning and the results
of the architectural ablations.

\subsection{Overall Predictive Performance (RQ1)}
\label{subsec:rq1}

Table~\ref{tab:main_results} reports the mean and standard
deviation across projects within each dataset. The primary
\method{} configuration uses labelled data from one
selected external project, while the baseline models use
labelled target-project data.

\begin{table}[t]
\centering
\caption{Performance by dataset family
(mean $\pm$ standard deviation across projects).}
\label{tab:main_results}
\scriptsize
\resizebox{\textwidth}{!}{%
\begin{tabular}{llcccc}
\toprule
Dataset & Model & Bal. Acc. & F1 & AP & ROC-AUC \\
\midrule
\multirow{5}{*}{AEEEM}
 & Random Forest$^{\dagger}$ & $0.605\pm0.078$ & $0.338\pm0.211$ & $0.439\pm0.184$ & $0.771\pm0.065$ \\
 & XGBoost$^{\dagger}$ & $0.585\pm0.049$ & $0.300\pm0.155$ & $0.442\pm0.195$ & $0.745\pm0.053$ \\
 & TabPFN$^{\ddagger}$ & $0.601\pm0.085$ & $0.313\pm0.225$ & $0.494\pm0.205$ & $0.819\pm0.055$ \\
 & DefectPFN-FT$^{\dagger}$ & $\mathbf{0.682\pm0.050}$ & $\mathbf{0.428\pm0.171}$ & $\mathbf{0.517\pm0.176}$ & $\mathbf{0.833\pm0.045}$ \\
 & DefectPFN$^{\ddagger,*}$ & $0.673\pm0.041$ & $0.424\pm0.136$ & $0.455\pm0.181$ & $0.725\pm0.079$ \\
\midrule
\multirow{5}{*}{JIRA}
 & Random Forest$^{\dagger}$ & $0.661\pm0.075$ & $\mathbf{0.454\pm0.164}$ & $0.592\pm0.130$ & $0.858\pm0.050$ \\
 & XGBoost$^{\dagger}$ & $0.664\pm0.054$ & $0.450\pm0.127$ & $0.531\pm0.136$ & $0.841\pm0.047$ \\
 & TabPFN$^{\ddagger}$ & $0.649\pm0.066$ & $0.430\pm0.152$ & $\mathbf{0.597\pm0.127}$ & $\mathbf{0.871\pm0.046}$ \\
 & DefectPFN-FT$^{\dagger}$ & $\mathbf{0.708\pm0.047}$ & $0.420\pm0.103$ & $0.453\pm0.120$ & $0.777\pm0.057$ \\
 & DefectPFN$^{\ddagger,*}$ & $0.706\pm0.047$ & $0.424\pm0.101$ & $0.450\pm0.119$ & $0.776\pm0.057$ \\
\midrule
\multirow{5}{*}{ReLink}
 & Random Forest$^{\dagger}$ & $0.657\pm0.055$ & $0.554\pm0.127$ & $0.703\pm0.167$ & $0.769\pm0.089$ \\
 & XGBoost$^{\dagger}$ & $\mathbf{0.665\pm0.057}$ & $0.568\pm0.120$ & $0.734\pm0.159$ & $0.792\pm0.101$ \\
 & TabPFN$^{\ddagger}$ & $0.653\pm0.063$ & $0.509\pm0.183$ & $0.788\pm0.154$ & $0.840\pm0.093$ \\
 & DefectPFN-FT$^{\dagger}$ & $0.649\pm0.060$ & $0.615\pm0.144$ & $0.811\pm0.158$ & $0.842\pm0.031$ \\
 & DefectPFN$^{\ddagger,*}$ & $0.664\pm0.048$ & $\mathbf{0.618\pm0.138}$ & $\mathbf{0.812\pm0.157}$ & $\mathbf{0.861\pm0.031}$ \\
\bottomrule
\end{tabular}}
\par\vspace{1mm}\raggedright\scriptsize
$^{\dagger}$ Parameters fitted or fine-tuned using labelled target data.\\
$^{\ddagger}$ No target-specific parameter updates: TabPFN uses labelled target context; DefectPFN uses labelled external source context.\\
$^{*}$ Primary single-source configuration.
\end{table}

\begin{figure}[!t]
\centering
\includegraphics[width=\linewidth]{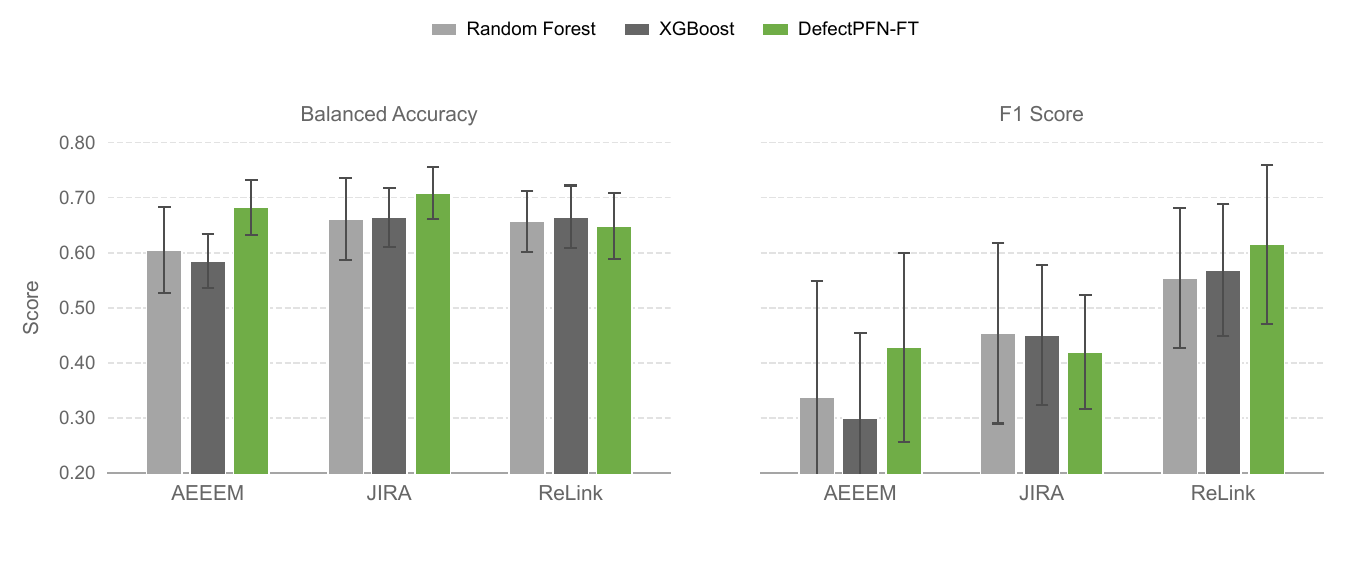}
\caption{Balanced accuracy and F1 of target-trained
classifiers and target-adapted DefectPFN-FT.}
\label{fig:fitted}
\end{figure}

\begin{figure}[!t]
\centering
\includegraphics[width=\linewidth]{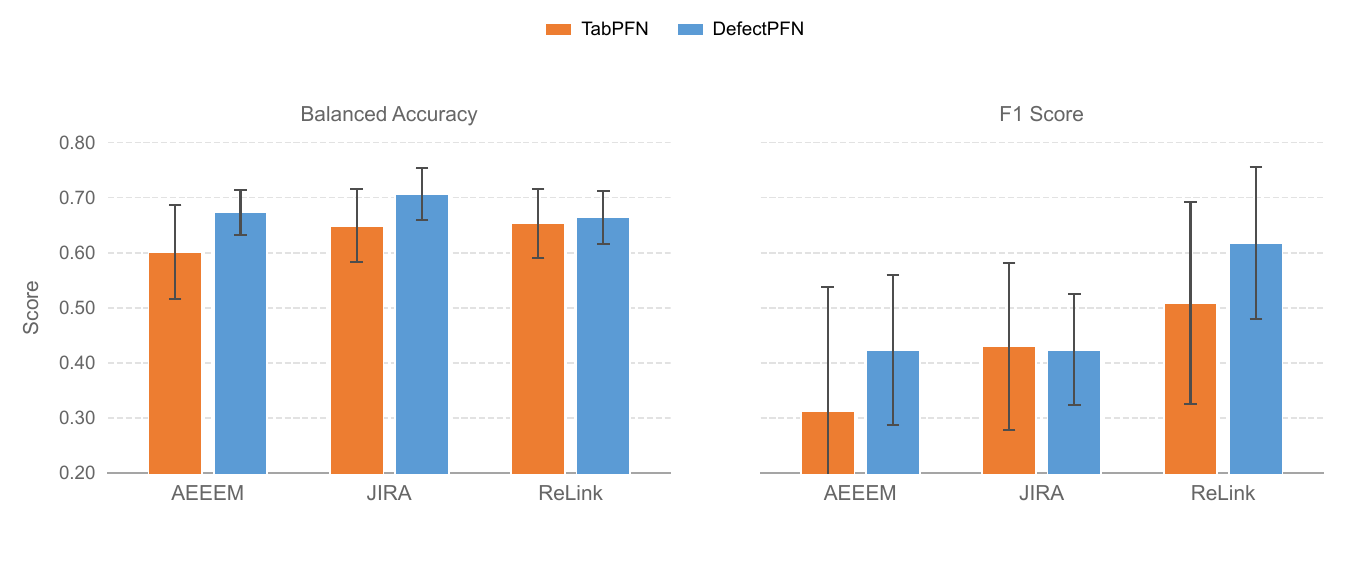}
\caption{Balanced accuracy and F1 of fixed-parameter
models using labelled target context (TabPFN) or
external source context (DefectPFN).}
\label{fig:contextual}
\end{figure}

On AEEEM, \method{} achieves balanced accuracy of
0.673 and F1 of 0.424, exceeding Random Forest,
XGBoost and \basepfn{} on both measures. These
results are close to those of \method{}-FT, which
achieves 0.682 and 0.428, respectively. However,
\basepfn{} performs better on AP (0.494 versus
0.455) and ROC-AUC (0.819 versus 0.725).
This difference shows that higher classification
performance at a fixed threshold does not
necessarily lead to better ranking performance. On JIRA, \method{} achieves balanced accuracy of
0.706, compared with 0.649 for \basepfn{}.
However, Random Forest obtains the highest F1
(0.454), while \basepfn{} achieves the highest
AP (0.597) and ROC-AUC (0.871). In contrast,
\method{} records AP of 0.450 and ROC-AUC of
0.776. On ReLink, the results differ.
\method{} achieves the highest F1 (0.618),
AP (0.812) and ROC-AUC (0.861) among the
evaluated models. Its balanced accuracy of
0.664 is also close to XGBoost's 0.665.
The results indicate that performance varies
across datasets and evaluation metrics. Figures~\ref{fig:fitted} and~\ref{fig:contextual}
compare balanced accuracy and F1 for models
with target-specific parameter updates and
those using fixed pretrained parameters.

\subsection{Effect of Target-Specific Fine-Tuning (RQ2)}
\label{subsec:rq2}

We examine whether target-specific fine-tuning improves
the performance of \method{}. On AEEEM,
\method{}-FT increases AP from 0.455 to 0.517 and
ROC-AUC from 0.725 to 0.833. Balanced accuracy
also increases from 0.673 to 0.682, while F1
changes from 0.424 to 0.428. These results show
that target-specific adaptation is associated
with better ranking performance on AEEEM. On JIRA, fine-tuning produces smaller differences.
Balanced accuracy increases from 0.706 to 0.708,
while AP and ROC-AUC increase from 0.450 to
0.453 and from 0.776 to 0.777, respectively.
F1 decreases slightly from 0.424 to 0.420.
On ReLink, the primary configuration performs
better across all four measures. Its F1 of
0.618 and ROC-AUC of 0.861 decrease to 0.615
and 0.842 under fine-tuning. These comparisons show that target-specific
adaptation does not improve performance
consistently across datasets. Since
\method{}-FT also uses labelled within-project
context and a different evaluation procedure,
the observed differences cannot be attributed
to parameter updates alone.

\subsection{Architectural Ablations (RQ3)}
\label{subsec:rq3}

We evaluate six inference configurations using the
same pretrained checkpoint. The primary
single-source configuration selects the
highest-ranked compatible source, while
\method{}-Multi uses several source projects.
Target Only removes cross-attention context
from the prediction head. No Direct Target
Summary removes the direct target-summary
representation but retains its role in gating
and fallback memory. Fallback Only excludes
source information from the attention memory,
while Uniform Gate assigns equal transfer
logits to compatible sources and retains the
learned fallback branch. Table~\ref{tab:ablation} reports the mean
and standard deviation across all 31 projects.

\begin{table}[t]
\centering
\caption{Architectural ablation results across all
31 projects (mean $\pm$ standard deviation).}
\label{tab:ablation}
\scriptsize
\resizebox{\textwidth}{!}{%
\begin{tabular}{lcccc}
\toprule
Variant & Bal. Acc. & F1 & AP & ROC-AUC \\
\midrule
DefectPFN & $\mathbf{0.694\pm0.048}$ & $\mathbf{0.455\pm0.131}$ & $\mathbf{0.509\pm0.188}$ & $\mathbf{0.781\pm0.069}$ \\
DefectPFN-Multi & $0.669\pm0.060$ & $0.418\pm0.096$ & $0.452\pm0.144$ & $0.759\pm0.065$ \\
Target Only & $0.663\pm0.060$ & $0.417\pm0.102$ & $0.452\pm0.144$ & $0.758\pm0.064$ \\
No Direct Target Summary & $0.676\pm0.058$ & $0.420\pm0.101$ & $0.452\pm0.142$ & $0.756\pm0.063$ \\
Fallback Only & $0.670\pm0.051$ & $0.409\pm0.140$ & $0.419\pm0.162$ & $0.741\pm0.052$ \\
Uniform Gate & $0.669\pm0.059$ & $0.418\pm0.096$ & $0.451\pm0.144$ & $0.759\pm0.065$ \\
\bottomrule
\end{tabular}}
\end{table}

The primary configuration achieves the highest mean
balanced accuracy (0.694), F1 (0.455), AP (0.509)
and ROC-AUC (0.781). Compared with
\method{}-Multi, F1 increases from 0.418
to 0.455 and AP from 0.452 to 0.509.
This suggests that selecting one compatible
source is more effective than multi-source
aggregation in the evaluated setting. Removing cross-attention context through Target
Only reduces balanced accuracy to 0.663 and
F1 to 0.417. No Direct Target Summary achieves
balanced accuracy of 0.676 and AP of 0.452,
while Fallback Only records the lowest AP
(0.419) and ROC-AUC (0.741). These results
show the contribution of source information,
target conditioning and fallback memory
to prediction. Uniform Gate produces results close to
\method{}-Multi, with F1 of 0.418 and
AP of 0.451. This configuration changes
the weighting of multiple sources rather
than the gate used in the primary
single-source setting. The ablation
results therefore support source selection
and the combination of source context
with fallback memory, although the effect
of individual components varies across
the configurations.

\section{Threats to Validity}
\label{sec:threats}

The synthetic task generator uses empirical software-metric
characteristics, including feature distributions and
feature--label relationships, from AEEEM, JIRA, ReLink
and Tera-PROMISE. Although the generated observations
are separate from the original project records, the
calibration includes information from the evaluation
dataset families. This may influence performance on
these datasets. Target defect labels are not used
during inference. The evaluation covers 31 projects with different metric
schemas, project sizes and defect distributions. Historical
defect labels may contain inaccuracies, and software
metrics capture only selected aspects of software
development \cite{shepperd2013data}. We report balanced
accuracy, F1, AP and ROC-AUC, together with means and
standard deviations across projects. Performance may
differ on other datasets and software systems.

\section{Conclusion}
\label{sec:conclusion}

We presented \method{}, a prior-fitted framework for
cross-project defect prediction without labelled target
data. The framework learns from synthetic source--target
tasks and combines semantic metric encoding, source
selection, a learned fallback representation and
cross-attention. Across 31 projects, \method{} achieves
higher balanced accuracy than \basepfn{} on AEEEM and
JIRA, although \basepfn{} performs better on AP and
ROC-AUC. On ReLink, \method{} achieves the highest F1,
AP and ROC-AUC among the evaluated models. Target-specific
fine-tuning produces mixed results, while the architectural
ablations favour single-source selection over multi-source
aggregation. The results show that prior-fitted learning
can support defect prediction without labelled target
data, although performance varies across datasets and
evaluation metrics. Future work can examine transfer
to additional project families.

\section*{Acknowledgements}
This research was conducted as part of the BT Ireland Innovation Centre (BTIIC) project and was funded by Invest Northern Ireland and BT.
% \section*{Declaration on Generative AI}

% ChatGPT (OpenAI) was used to assist with manuscript
% drafting, language editing and improving the clarity
% and organisation of the text. The research ideas,
% methodology, experimental results and conclusions
% were developed and evaluated by the authors.
% All AI-assisted content was reviewed and revised
% by the authors, who take full responsibility for
% the accuracy, originality and integrity of the work.

\bibliographystyle{spmpsci}
\bibliography{references}
\end{document}